\documentclass[11pt]{article}

\usepackage[margin=1in]{geometry}
\usepackage{amsmath,amssymb,amsthm,mathtools}
\usepackage{microtype}
\usepackage{enumitem}
\usepackage{hyperref}
\usepackage{booktabs}
\usepackage{graphicx}

\hypersetup{colorlinks=true,linkcolor=red,citecolor=blue,urlcolor=green}

\title{Peeling-Based Recovery of Planted Cliques\\ in Vertex-Partitioned Secure Multiparty Computation}
\author{Yash Khanna\\[2pt]}
\date{}

\newtheorem{theorem}{Theorem}
\newtheorem{lemma}{Lemma}
\newtheorem{corollary}{Corollary}
\newtheorem{proposition}{Proposition}
\newtheorem{definition}{Definition}
\newtheorem{remark}{Remark}

\newcommand{\F}{\mathcal{F}}
\newcommand{\View}{\operatorname{View}}
\newcommand{\Sim}{\operatorname{Sim}}
\newcommand{\core}{\operatorname{core}}

\begin{document}
\maketitle

\begin{abstract}
The Densest $k$-Subgraph problem (DkS) asks to compute a set of at most $k$ vertices that induces the maximum possible edge weight. We study a semi-random variant of this problem in which a planted set of $k$ vertices induces a clique, cross edges are added independently at random, and the graph induced on the remaining vertices satisfies a hereditary density bound. A monotone adversary is allowed to delete cross edges and edges in the background graph, but cannot delete edges of the planted clique.

We ask whether the planted clique can be recovered by a simple combinatorial algorithm. We show that, for a suitable range of parameters, Charikar's minimum-degree peeling algorithm never removes a planted vertex. In particular, writing $\Delta=1-2\gamma-\delta$, we prove that if $\Delta>0$ and $k-1=\Omega(\Delta^{-2}\log n)$, then, with high probability, the set returned by peeling contains the entire planted clique, and it \emph{equals} the planted clique when peeling is run down to $k$ vertices. Equivalently, the $(k-1)$-core of the graph is exactly the planted clique.

We also study the secure execution of this algorithm in the vertex-partitioned MPC model. We give a protocol that needs only one secure minimum selection per iteration, since degree shares can be maintained locally, and prove it secure in the hybrid model with respect to a functionality that reveals the peeling order. Using the core characterization, we then give a second protocol that reveals only the final set and not the peeling order. The second protocol takes $R=n-k$ rounds in the worst case; when a public lower bound $\Delta_0\le\Delta$ is available, we show that $O(\Delta_0^{-1}\log n)$ rounds suffice with high probability. Finally, we express the communication and round complexity of both protocols in terms of the costs of standard secure primitives.
\end{abstract}

\section{Introduction}

Given a weighted undirected graph $G=(V,E,w)$ with non-negative edge weights and an integer $k$, the Densest $k$-Subgraph problem (DkS) asks to compute a set $S\subseteq V$ of cardinality at most $k$ such that the total weight of the edges inside $S$ is maximized. Computing a densest $k$-subgraph is a fundamental NP-hard problem. Despite extensive study, there remains a large gap between the known approximation algorithms and the known hardness results; see, for example, \cite{10.1145/1806689.1806719,10.1145/3055399.3055412}.

Given the difficulty of the problem on general graphs, a natural question is whether there are families of instances for which the problem becomes easier. One approach is to study semi-random models, in which some parts of the instance are chosen arbitrarily while other parts are generated randomly. Such models have been studied for several graph problems, including independent set and graph partitioning; see, for example, \cite{10.1006/jcss.2001.1773}. For DkS, Khanna and Louis introduced semi-random models with a planted dense subgraph and gave algorithms that recover a large part of the planted solution \cite{khanna_et_al:LIPIcs.FSTTCS.2020.27}.

In this work, we consider a particularly structured planted instance in which the planted subgraph is a clique. We ask whether the planted vertices can be retained by Charikar's greedy peeling procedure \cite{646688.702972}. We also ask whether this procedure can be carried out securely when the graph is distributed among several parties.

\subsection{Our model and results}

We consider a graph on $n$ vertices and a planted set $S$ of size $k$. Every pair of vertices in $S$ is connected by an edge of weight one. For every pair in $S\times(V\setminus S)$, we independently add an edge of weight one with probability $p=\delta(k-1)/k$. The graph induced on $V\setminus S$ is arbitrary, subject to a hereditary density condition. Finally, a monotone adversary may delete cross edges and background edges, but cannot delete edges inside $S$.

The main assumption on the background graph is that every subset $B\subseteq V\setminus S$ has total internal edge weight at most $\gamma(k-1)|B|$. This condition ensures that no subset of the background graph is too dense. We show that, when $2\gamma+\delta<1$ with a suitable gap, every nonempty set of remaining background vertices contains a vertex whose degree into the current graph is strictly smaller than $k-1$. On the other hand, every planted vertex has degree at least $k-1$ as long as all planted vertices are present. It follows that minimum-degree peeling removes background vertices before it removes any planted vertex.

\paragraph{Recovery.} Let $\Delta=1-2\gamma-\delta$. Our main theorem (Theorem~\ref{thm:recovery}) shows that if $\Delta>0$ and $k-1$ is sufficiently large compared with $\Delta^{-2}\log n$, then, with high probability, peeling stopped when the remaining graph has at most $(1+\theta)k$ vertices returns a set $T\supseteq S$. For $\theta<1/k$, in particular $\theta=0$, this gives \emph{exact} recovery, $T=S$. For larger $\theta$ the output may contain additional background vertices. We also show (Proposition~\ref{prop:core}) that, with the same probability, the $(k-1)$-core of the graph is exactly $S$. The randomness is used only to bound cross-degrees, so the argument is deterministic once this bound is given (Remark~\ref{rem:det}).

\paragraph{Secure computation.} We then consider the secure computation of the peeling procedure in the vertex-partitioned MPC model, where each party holds a subset of vertices and the edges incident to those vertices.
\begin{itemize}[leftmargin=*]
  \item Protocol~1 maintains additive shares of the degree vector locally, so that each iteration costs a single secure minimum selection and no re-aggregation of degrees. Since the selected vertex is announced, it reveals the peeling order; we make this leakage explicit in the ideal functionality and prove security with respect to it (Theorem~\ref{thm:security}).
  \item Protocol~2 uses the core characterization to avoid minimum selection. It performs a fixed number of rounds of simultaneous threshold peeling on secret-shared data and reveals only the final set (Theorem~\ref{thm:core-security}). It takes $R=n-k$ rounds in the worst case. When a public lower bound $\Delta_0\le\Delta$ is available, each round removes at least a $\Delta/2$ fraction of the remaining background vertices (Lemma~\ref{lem:shrink}), so $\lceil 2\ln n/\Delta_0\rceil$ rounds suffice; if no such bound is public, the protocol uses $R=n-k$, and the round length is not revealed.
\end{itemize}

\subsection{Proof overview}

The recovery proof has two main steps. We first use a Chernoff bound and a union bound to show that, with high probability, every background vertex has cross-degree at most $(\delta+\Delta/2)(k-1)$. This bound continues to hold after the adversary deletes cross edges. We then fix an arbitrary nonempty subset $B$ of the remaining background vertices. The hereditary density condition bounds the total degree contributed by edges inside $B$, while the cross-degree bound controls the edges between $B$ and $S$. These two bounds show that the average degree of vertices in $B$ is strictly less than $k-1$. Hence at least one background vertex has degree below $k-1$. Since every planted vertex has degree at least $k-1$, a minimum-degree vertex must lie in the background. Applying this argument at every iteration proves the recovery theorem, and a short additional argument gives the core characterization.

The MPC protocols follow the same structure. In Protocol~1 the parties keep additive shares of the active degree vector, use secure minimum selection to identify the next vertex, and update their shares locally. In Protocol~2 the parties instead compare shared degrees with the public threshold $k-1$ and remove all vertices below it at once. The averaging argument above shows more than the existence of one low-degree vertex: a constant fraction (depending on $\Delta$) of the background falls below the threshold, which gives the logarithmic bound on the number of rounds when a public lower bound on $\Delta$ is available. The security proofs are applications of sequential composition in the hybrid model.

\subsection{Related work}
\paragraph{Planted cliques and peeling.} The problem of finding a clique planted in a random graph was studied by Jerrum and by Ku\v{c}era \cite{jerrum1992large,kucera1995expected}. Alon, Krivelevich, and Sudakov gave a spectral algorithm that succeeds when the clique has size $\Omega(\sqrt{n})$ \cite{alon1998hidden}, and Feige and Krauthgamer used semidefinite programming, which also tolerates certain semi-random perturbations \cite{feige2000hidden}. Feige and Ron showed that repeatedly removing low-degree vertices is a useful first phase for finding hidden cliques \cite{feige2010linear}. For the densest subgraph problem, Bahmani, Kumar, and Vassilvitskii remove many low-degree vertices in each pass and use an averaging argument to bound the number of passes \cite{bahmani2012densest}; our bound for parallel peeling follows the same idea.

\paragraph{Secure computation.}
Secure multiparty computation allows parties holding private inputs to evaluate a joint function while restricting the information revealed by the computation. General feasibility results were established by Goldreich, Micali, and Wigderson and, in an information-theoretic setting, by Ben-Or, Goldwasser, and Wigderson \cite{goldreich1987mentalgame,benor1988completeness}. Secret sharing is a standard tool for constructing such protocols; we refer to Cramer, Damg\aa rd, and Nielsen for a systematic treatment of MPC and secret sharing \cite{cramer2015secure}. Concrete arithmetic MPC protocols include SPDZ, which combines secret sharing with techniques based on somewhat homomorphic encryption \cite{damgard2012spdz}.

Secure computation has also been applied to graph algorithms. Blanton, Steele, and Alisagari give data-oblivious algorithms for problems including breadth-first search, shortest paths, minimum spanning trees, and maximum flow \cite{blanton2013dataoblivious}. Araki et al. study scalable secure graph analysis using MPC techniques \cite{araki2021securegraph}. These works motivate the study of graph computation under privacy constraints. Our focus is narrower: we consider minimum-degree peeling and core computation in a vertex-partitioned input model, and make the information revealed by the peeling order an explicit part of the functionality. The protocols in this paper are stated in a hybrid model; their end-to-end efficiency and security depend on the concrete realization of the secure primitives.

\section{Preliminaries and Model}

\subsection{Notation}

For a weighted undirected graph $G=(V,E,w)$ and a subset $U\subseteq V$, let
\[
  \rho(U)=\sum_{\{u,v\}\subseteq U}w(\{u,v\})
\]
denote the total weight of edges induced by $U$. For a vertex $v$ and a set $U$ containing $v$, let
\[
  \deg_U(v)=\sum_{u\in U\setminus\{v\}}w(\{u,v\}).
\]
We write $e(A,B)$ for the total weight of edges with one endpoint in $A$ and the other in $B$, when $A$ and $B$ are disjoint.

For a real $d\geq 0$, a set $C\subseteq V$ is \emph{$d$-closed} if $\deg_C(v)\geq d$ for every $v\in C$ (the empty set is $d$-closed). If $C_1,C_2$ are $d$-closed then so is $C_1\cup C_2$, since degrees can only increase when vertices are added. The \emph{$d$-core} $\core_d(G)$ is the union of all $d$-closed sets; it is the unique maximal $d$-closed set.

\subsection{The planted-clique model}

We now define the semi-random model studied in this paper.

\begin{definition}[Planted-clique model]
An instance of $\mathrm{PC}(n,k,\delta,\gamma)$ is generated as follows:
\begin{enumerate}[leftmargin=*]
  \item Partition $V$ into two sets $S$ and $V\setminus S$, where $|S|=k$.
  \item Add an edge of weight one between every pair of distinct vertices in $S$. Thus, $G[S]=K_k$.
  \item For every pair in $S\times(V\setminus S)$, independently add an edge of weight one with probability
  \[
    p=\frac{\delta(k-1)}{k}.
  \]
  \item Add edges of arbitrary non-negative weights between vertices in $V\setminus S$, subject to
  \[
    \rho(B)\leq \gamma(k-1)|B|
    \qquad\text{for every }B\subseteq V\setminus S.
  \]
  \item (Monotone adversary) Arbitrarily delete edges added in Steps 3 and 4. Edges inside $S$ cannot be deleted.
\end{enumerate}
The resulting graph is an instance of $\mathrm{PC}(n,k,\delta,\gamma)$.
\end{definition}

We assume throughout that $k\geq 2$ and $\delta,\gamma\geq 0$. The condition used in our main theorem, $2\gamma+\delta<1$, implies $p<1$.

\begin{remark}\label{rem:hered}
The background condition is hereditary: it must hold for every subset of $V\setminus S$, and not only for the entire background graph. This is important because the peeling algorithm considers progressively smaller subsets of the background. Equivalently, the maximum density $\max_{B}\rho(B)/|B|$ of the background is at most $\gamma(k-1)$, which is the quantity that governs Charikar-style peeling.
\end{remark}

\begin{remark}[Regime]\label{rem:regime}
The hereditary condition forces the background to have average degree at most $2\gamma(k-1)<k-1$. It therefore covers sparse or moderately dense backgrounds, but not, for example, a $G(n,1/2)$ background with $k=o(n)$. For such a background $\rho(V\setminus S)\approx (n-k)^2/4$, and the condition with $\gamma<1/2$ forces $k=\Omega(n)$. The algorithm is also not oblivious to $k$: it needs $k$ (or a bound on it) to stop, and Protocol~2 needs it for the threshold.
\end{remark}

\subsection{The vertex-partitioned MPC model}

There are $m$ parties $P_1,\ldots,P_m$. Party $P_i$ owns a subset $V_i\subseteq V$, where the sets $V_1,\ldots,V_m$ form a partition of $V$. Party $P_i$ holds the edges incident to vertices in $V_i$. Thus, an edge may be known to both parties that own its endpoints. To avoid double counting, we assign each edge to the party owning its endpoint with the smaller public vertex identifier; let $E_i$ be the set of edges assigned to $P_i$ and $w_i(u,v)$ the weight of $\{u,v\}$ if $\{u,v\}\in E_i$ and $0$ otherwise. Then $w=\sum_i w_i$.

The parties wish to execute an algorithm on the union graph without revealing their private graph inputs beyond the output specified by the functionality. We consider semi-honest adversaries corrupting a set of parties within the corruption threshold supported by the underlying MPC protocol. This is a standard simulation-based way to formulate privacy guarantees for MPC; see, for example, \cite{cramer2015secure}. The numbers $n$, $m$, $k$, $\theta$, the partition $(V_i)$, and the vertex identifiers are public.

\subsection{Minimum-degree peeling}

We use the following version of Charikar's peeling algorithm \cite{646688.702972}. Initially, $W_0=V$. At iteration $t$, choose
\[
  v_t\in\arg\min_{v\in W_t}\deg_{W_t}(v)
\]
and set $W_{t+1}=W_t\setminus\{v_t\}$. Ties are broken according to a fixed public ordering of the vertices. For a parameter $\theta\geq 0$, the algorithm stops when $|W_t|\leq(1+\theta)k$ and returns the current set $T=W_t$. Since $|W_t|=n-t$, the number of iterations
\[
  r=\max\{0,\;n-\lfloor(1+\theta)k\rfloor\}
\]
is a public quantity.

\section{Recovery by Minimum-Degree Peeling}

Let
\[
  d=k-1\qquad\text{and}\qquad \Delta=1-2\gamma-\delta.
\]
We will show that if $\Delta>0$ and $d$ is sufficiently large, then peeling preserves all vertices of the planted clique.

\subsection{Bounding the cross-degrees}

For each $u\in V\setminus S$, let $X_u$ denote the number of cross edges incident to $u$ before the monotone adversary acts. By construction,
\[
  X_u\sim\operatorname{Bin}\left(k,\frac{\delta d}{k}\right),
  \qquad \mathbb{E}[X_u]=\delta d.
\]

\begin{lemma}[Uniform cross-degree bound]\label{lem:cross}
Suppose $\Delta>0$. Then
\[
\Pr\left[\exists u\in V\setminus S:\
 X_u>\left(\delta+\frac{\Delta}{2}\right)d\right]
\leq n\exp\left(-\frac{\Delta^2d}{8(\delta+\Delta/6)}\right).
\]
The same upper bound on the cross-degrees holds after any monotone adversarial deletion of cross edges.
\end{lemma}

\begin{proof}
Fix a vertex $u\in V\setminus S$. Since $X_u$ is binomial with mean $\mu=\delta d$ and variance at most $\mu$, the Bernstein form of the Chernoff bound gives, for every $t>0$,
\[
  \Pr[X_u\geq\mu+t]
  \leq \exp\left(-\frac{t^2}{2(\mu+t/3)}\right).
\]
Taking $t=\Delta d/2$, we obtain
\[
  \Pr\left[X_u>\left(\delta+\frac{\Delta}{2}\right)d\right]
  \leq \exp\left(-\frac{\Delta^2d}{8(\delta+\Delta/6)}\right).
\]
The claimed bound follows by taking a union bound over all vertices in $V\setminus S$. Since the adversary only deletes cross edges, it can only decrease the cross-degree of each vertex. This proves the lemma.
\end{proof}

\begin{corollary}\label{cor:cross}
For any fixed constant $c>0$, if
\[
  d\geq 8(c+1)(\delta+\Delta/6)\Delta^{-2}\ln n,
\]
then, with probability at least $1-n^{-c}$,
\[
  \deg_{S}(u)\leq\left(\delta+\frac{\Delta}{2}\right)d
  \qquad\text{for every }u\in V\setminus S,
\]
where $\deg_S(u)$ denotes the cross-degree from $u$ into $S$.
\end{corollary}

\subsection{A low-degree vertex in the background}

\begin{lemma}\label{lem:low}
Suppose the event in Corollary~\ref{cor:cross} holds. Let $B\subseteq V\setminus S$ be nonempty, and suppose that every vertex of $S$ is still present. Then there is a vertex $u\in B$ such that
\[
  \deg_{S\cup B}(u)<d.
\]
\end{lemma}

\begin{proof}
The sum of the degrees of vertices in $B$, in the graph induced by $S\cup B$, is
\[
  \sum_{u\in B}\deg_{S\cup B}(u)=2\rho(B)+e(S,B).
\]
By the hereditary density condition,
\[
  2\rho(B)\leq 2\gamma d|B|.
\]
Also, by Corollary~\ref{cor:cross},
\[
  e(S,B)\leq |B|\left(\delta+\frac{\Delta}{2}\right)d.
\]
Combining these inequalities, we get
\begin{align*}
  \frac{1}{|B|}\sum_{u\in B}\deg_{S\cup B}(u)
  &\leq \left(2\gamma+\delta+\frac{\Delta}{2}\right)d\\
  &=\left(1-\frac{\Delta}{2}\right)d\\
  &<d.
\end{align*}
Therefore, at least one vertex in $B$ has degree strictly smaller than $d$.
\end{proof}

\subsection{The recovery theorem}

\begin{theorem}[Recovery by peeling]\label{thm:recovery}
Let $G$ be an instance of $\mathrm{PC}(n,k,\delta,\gamma)$ and let $\Delta=1-2\gamma-\delta$. Suppose $\Delta>0$. For any fixed constant $c>0$, if
\[
  k-1\geq 8(c+1)(\delta+\Delta/6)\Delta^{-2}\ln n,
\]
then, with probability at least $1-n^{-c}$, for every $\theta\geq 0$ minimum-degree peeling stopped when the remaining graph has at most $(1+\theta)k$ vertices returns a set $T$ such that
\[
  S\subseteq T .
\]
In particular, if $\theta<1/k$ (e.g.\ $\theta=0$), then $T=S$.
\end{theorem}

\begin{proof}
By Corollary~\ref{cor:cross}, with probability at least $1-n^{-c}$, every vertex outside $S$ has cross-degree at most $(\delta+\Delta/2)d$. We condition on this event.

We prove by induction that every vertex removed by the peeling algorithm belongs to $V\setminus S$, until the algorithm terminates. Initially, all vertices of $S$ are present. Suppose that at some iteration the current vertex set is $W=S\cup B$, where $B$ is a nonempty subset of $V\setminus S$. By Lemma~\ref{lem:low}, there is a vertex $u\in B$ with $\deg_W(u)<d$. On the other hand, every vertex $v\in S$ has all its $k-1=d$ clique edges present, and hence $\deg_W(v)\geq d$. It follows that every minimum-degree vertex of $W$, under any tie-breaking rule, belongs to $B$.

Thus, as long as a background vertex remains, the algorithm removes a background vertex and does not remove any vertex of $S$. Since the stopping threshold $(1+\theta)k$ is at least $k$, the algorithm stops without removing a planted vertex. Therefore, $S\subseteq T$.

For the last claim, $|T|\leq\lfloor(1+\theta)k\rfloor=k$ when $\theta<1/k$. Together with $S\subseteq T$ and $|S|=k$ this gives $T=S$.
\end{proof}

\begin{proposition}[The planted clique is the $(k-1)$-core]\label{prop:core}
Under the assumptions of Theorem~\ref{thm:recovery}, with probability at least $1-n^{-c}$,
\[
  \core_{k-1}(G)=S.
\]
\end{proposition}

\begin{proof}
Condition on the event of Corollary~\ref{cor:cross}. The set $S$ is $d$-closed because it is a clique on $k$ vertices, so $S\subseteq C:=\core_d(G)$. Write $C=S\cup B$ with $B\subseteq V\setminus S$. If $B\neq\emptyset$, Lemma~\ref{lem:low} gives $u\in B$ with $\deg_C(u)<d$, contradicting that $C$ is $d$-closed. Hence $B=\emptyset$ and $C=S$.
\end{proof}

\begin{remark}[Deterministic core of the argument]\label{rem:det}
The probabilistic assumption is used only through the event of Corollary~\ref{cor:cross}. Theorem~\ref{thm:recovery} and Proposition~\ref{prop:core} hold verbatim, with probability one, for any weighted graph in which (a) $G[S]$ is complete with unit weights, (b) $\rho(B)\le\gamma d|B|$ for all $B\subseteq V\setminus S$, and (c) every $u\in V\setminus S$ has $\deg_S(u)\leq(\delta+\Delta/2)d$. In particular, the monotone adversary cannot hurt: deleting cross or background edges preserves (b) and (c), and never decreases the degree of a planted vertex below $d$.
\end{remark}

\begin{remark}[Role of $\theta$]
With $\theta<1/k$ the output is exactly the planted clique. Larger $\theta$ stops peeling earlier, so it shortens the secure protocol by $\lfloor\theta k\rfloor$ iterations, but it returns a superset of $S$ that may contain background vertices.
\end{remark}

\section{Secure Peeling in the Vertex-Partitioned MPC Model}

We now describe a secure implementation of the peeling algorithm. Since the minimum-degree vertex is revealed at every iteration, the protocol reveals the complete peeling order. We define the ideal functionality accordingly. Section~\ref{sec:core} then gives a protocol that reveals only the final set.

\subsection{Ideal functionality}

\begin{definition}[Peeling-order functionality]\label{def:ideal}
The functionality $\F_{\mathrm{PeelOrder}}$ receives the private graph inputs of all parties and the public parameter $\theta$. It reconstructs the union graph internally, executes the specified minimum-degree peeling algorithm, and returns to every party
\[
  (\pi,T),\qquad \pi=(v_0,v_1,\ldots,v_{r-1}),
\]
where $\pi$ is the ordered sequence of removed vertices and $T=V\setminus\pi$ is the final surviving set. The functionality reveals no individual degree values.
\end{definition}

\subsection{Secure primitive}

We assume the availability of the following secure functionality, implemented by an MPC protocol under a specified corruption threshold.

\paragraph{Secure minimum selection $\F_{\min}$.}
The parties input a public active set $W\subseteq V$ and additive shares $\{[x_v]_i\}_{i\in[m]}$ over $\mathbb{Z}_q$ of a vector $(x_v)_{v\in W}$. The functionality reconstructs $x_v=\sum_i[x_v]_i \bmod q$, and returns to all parties the index $\arg\min_{v\in W}x_v$, with ties broken by the fixed public ordering. It reveals nothing else. The input sharing need not be randomized: $\F_{\min}$ is defined for every valid sharing.

\subsection{Protocol}

The key observation is that the degree vector is already additively shared by the parties' local contributions. For $v\in V$ let
\[
  c_i(v)=\sum_{u\in V}w_i(u,v).
\]
Then $\sum_i c_i(v)=\deg_V(v)$ by the edge-ownership rule, so no interaction is needed to obtain a sharing of the degrees. Removing a vertex only subtracts, from each share, the removed edge weight held by the same party, which is again a local operation.

\medskip
\noindent\textbf{Protocol 1: Secure minimum-degree peeling.}

\begin{enumerate}[leftmargin=*]
  \item Set $W_0=V$. Each party $P_i$ computes $c_i(v)=\sum_{u\in V}w_i(u,v)$ for every $v\in V$.
  \item For $t=0,1,\ldots,r-1$:
  \begin{enumerate}[label=(\alph*),leftmargin=*]
    \item The parties invoke $\F_{\min}$ with active set $W_t$ and shares $([c_i(v)])_{v\in W_t}$, and learn $v_t$.
    \item Each party sets $W_{t+1}=W_t\setminus\{v_t\}$ and, for every $u\in W_{t+1}$, updates $c_i(u)\leftarrow c_i(u)-w_i(u,v_t)$.
  \end{enumerate}
  \item Every party outputs $T=W_r$ and $\pi=(v_0,\ldots,v_{r-1})$.
\end{enumerate}

\medskip
By induction on $t$, at the start of iteration $t$ we have $\sum_i c_i(u)=\deg_{W_t}(u)$ for every $u\in W_t$. Hence $\F_{\min}$ returns exactly the vertex $v_t$ chosen by the peeling algorithm of Section~2.4. There is no per-iteration degree aggregation; only one secure minimum selection is needed per iteration.

\begin{remark}
If the chosen backend for $\F_{\min}$ requires uniformly random shares, the parties can perform a single randomization step before iteration~$0$, for instance by adding a fresh zero-sharing of each $c(v)$. The local update in step~2(b) preserves this: if $(s_1,\ldots,s_m)$ is uniform subject to $\sum_i s_i=x$, then $(s_1-w_1,\ldots,s_m-w_m)$ is uniform subject to $\sum_i(s_i-w_i)=x-\sum_iw_i$. So one randomization suffices for all iterations.
\end{remark}

\subsection{Arithmetic representation}

For an exact implementation over a finite ring, assume that all edge weights are non-negative integers bounded by $w_{\max}$. Every degree lies in $\{0,\ldots,(n-1)w_{\max}\}$, so a sufficient condition to represent every vertex degree without modular wraparound is
\[
  q>(n-1)w_{\max}.
\]
If the graph has non-integral edge weights, the protocol must specify a fixed-point encoding and account for its precision. Additive secret sharing over a finite ring does not, by itself, introduce rounding error.

\section{Security Analysis}

We consider semi-honest adversaries corrupting a set of parties within the threshold supported by the underlying MPC backend. The security statement below is in the hybrid model, where the secure minimum-selection functionality is available as an ideal subroutine.

\begin{definition}[Simulation-based security]\label{def:sec}
Let $\F$ be a deterministic functionality with a common output $y=\F(x_1,\ldots,x_m)$. A protocol $\Pi$ securely realizes $\F$ if (i) correctness: all parties output $y$ in $\Pi$, and (ii) for every allowed probabilistic polynomial-time semi-honest adversary $\mathcal{A}$ corrupting a set $C$ of parties there is a probabilistic polynomial-time simulator $\Sim$ such that
\[
  \View^{\Pi}_{\mathcal{A}}(x_1,\ldots,x_m)\approx_c
  \Sim(1^\kappa,x_{C},y),
\]
where $x_{C}$ denotes the private inputs of the corrupted parties.
\end{definition}

\begin{theorem}[Security in the hybrid model]\label{thm:security}
Protocol~1 securely realizes $\F_{\mathrm{PeelOrder}}$ in the $\F_{\min}$-hybrid model against semi-honest adversaries. If the minimum-selection protocol securely realizes $\F_{\min}$ under the same corruption and setup assumptions, then the protocol obtained by replacing $\F_{\min}$ with it also securely realizes $\F_{\mathrm{PeelOrder}}$.
\end{theorem}

\begin{proof}
\emph{Correctness.} By the invariant after the protocol description, in each iteration $\F_{\min}$ reconstructs $\deg_{W_t}(\cdot)$ and returns the vertex that peeling selects with the same public tie-breaking. By induction the sequence of removed vertices and active sets coincides with that of $\F_{\mathrm{PeelOrder}}$, so every party outputs $(\pi,T)$.

\emph{Simulation in the hybrid model.} Given the corrupted parties' inputs $x_C$ and the ideal output $(\pi,T)$, the simulator $\Sim$ sets $W_0=V$ and, for $t=0,\ldots,r-1$:
\begin{enumerate}[leftmargin=*]
  \item it computes the corrupted parties' current shares $c_i(u)$ for $i\in C$ and $u\in W_t$; these depend only on $x_C$ and on $v_0,\ldots,v_{t-1}$;
  \item it outputs these as the corrupted parties' inputs to the $t$-th call of $\F_{\min}$, and the value $v_t=\pi_t$ as that call's output;
  \item it sets $W_{t+1}=W_t\setminus\{v_t\}$ and updates the corrupted parties' shares by the local rule.
\end{enumerate}
In the hybrid model the view of the corrupted parties consists of their inputs, their local computation, and the outputs $v_0,\ldots,v_{r-1}$ of the $\F_{\min}$ calls. By correctness, these are exactly what $\Sim$ produces, so the simulated and real views are identical. Local operations are deterministic functions of this data, so they add nothing to the view.

\emph{Instantiation.} Replacing each $\F_{\min}$ call by a secure protocol and applying sequential composition: the corrupted view of the $t$-th call is replaced by the output of the simulator of the minimum-selection protocol, run on the corrupted parties' inputs above and on the output $\pi_t$. The resulting view is computationally indistinguishable from the real one by a standard hybrid argument over the $r$ calls. $\Sim$ uses only $x_C$ and $(\pi,T)$.
\end{proof}

\paragraph{Leakage.} The protocol reveals the public parameters, the removal sequence, and the final surviving set. It does not reveal individual degree values or the complete adjacency matrix. The order $\pi$ can be informative about the background: it is a full degeneracy-like ordering of the graph. In the planted-clique model with $\theta<1/k$ the set $T$ already equals the planted clique, so the additional leakage over the intended output is exactly $\pi$. Theorem~\ref{thm:security} does not establish security for a functionality that reveals only $T$; this is addressed in the next section.

\paragraph{Implementation requirement.} Theorem~\ref{thm:security} is a hybrid-model composition result. An end-to-end implementation must specify the MPC backend, corruption threshold, setup assumptions, authenticated communication, and concrete costs of $\F_{\min}$.

\section{Hiding the Peeling Order via Threshold Peeling}\label{sec:core}

The recovery result is really a statement about the core (Proposition~\ref{prop:core}), and the core does not depend on any removal order. This lets us compute $S$ while revealing only the final set.

\subsection{Functionality and parallel peeling}

\begin{definition}[Core functionality]
For a public integer $d$, $\F_{\mathrm{Core}}$ receives the private graph inputs of all parties, computes $\core_d(G)$, and returns it to every party. It reveals nothing else, apart from the public parameters.
\end{definition}

In the planted-clique model with $d=k-1$, $\F_{\mathrm{Core}}$ outputs exactly the same set $S$ as $\F_{\mathrm{PeelOrder}}$ with $\theta<1/k$, with probability at least $1-n^{-c}$ (Theorem~\ref{thm:recovery}, Proposition~\ref{prop:core}), but it does not reveal $\pi$.

\emph{Parallel threshold peeling.} Let $A_0=V$ and
\[
  A_{s+1}=\{v\in A_s:\ \deg_{A_s}(v)\geq d\}.
\]

\begin{lemma}\label{lem:parallel}
For every $s\ge 0$, $\core_d(G)\subseteq A_s$. If $R\geq n-|\core_d(G)|$, then $A_R=\core_d(G)$.
\end{lemma}

\begin{proof}
Let $C=\core_d(G)$. We show $C\subseteq A_s$ by induction. It holds for $s=0$. If $C\subseteq A_s$ and $v\in C$ then $\deg_{A_s}(v)\geq\deg_C(v)\geq d$, so $v\in A_{s+1}$.

If $A_{s+1}=A_s$ for some $s$ then $A_s$ is $d$-closed and hence $A_s\subseteq C$, i.e.\ $A_s=C$, and then $A_{s'}=C$ for all $s'\geq s$. Otherwise each round removes at least one vertex of $V\setminus C$. Since $|V\setminus C|=n-|C|$, after $R\geq n-|C|$ rounds we must have reached $A_s=C$.
\end{proof}

In the planted-clique model the clique $S$ is always $(k-1)$-closed, so $|\core_{k-1}(G)|\geq k$ and $R=n-k$ rounds always suffice. With high probability far fewer rounds are needed, because each round removes a fixed fraction of the remaining background.

\begin{lemma}[Geometric decay of the background]\label{lem:shrink}
Suppose $\Delta>0$, $d=k-1\geq 1$, and the event of Corollary~\ref{cor:cross} holds. Let $B_s=A_s\setminus S$. Then for every $s\geq 0$,
\[
  |B_{s+1}|\leq\left(1-\frac{\Delta}{2}\right)|B_s| .
\]
Consequently, if $0<\Delta_0\leq\Delta$ and $R\geq\lceil 2\ln n/\Delta_0\rceil$, then $A_R=S=\core_d(G)$.
\end{lemma}

\begin{proof}
The set $S$ is $d$-closed, so $S\subseteq A_s$ by Lemma~\ref{lem:parallel}, and hence $A_s=S\cup B_s$. Every vertex of $B_{s+1}$ is a vertex of $B_s$ whose degree in $A_s$ is at least $d$. Degrees are non-negative, and the computation in the proof of Lemma~\ref{lem:low} bounds their sum over $B_s$. Therefore
\[
  d\,|B_{s+1}|\leq\sum_{u\in B_s}\deg_{A_s}(u)\leq\left(1-\frac{\Delta}{2}\right)d\,|B_s| .
\]
Dividing by $d$ gives the first claim. Iterating it,
\[
  |B_R|\leq\left(1-\frac{\Delta}{2}\right)^{R}|B_0|\leq e^{-R\Delta/2}(n-k)<1
\]
when $R\geq 2\ln n/\Delta_0$, since $\Delta_0\leq\Delta$ and $n-k<n$. Hence $B_R=\emptyset$. Finally, $\core_d(G)=S$ by Proposition~\ref{prop:core}, whose proof uses only the same event.
\end{proof}

\begin{remark}[Public lower bound on $\Delta$]\label{rem:delta0}
Lemma~\ref{lem:shrink} requires a \emph{public} lower bound $\Delta_0\le\Delta$. Recall that $\Delta=1-2\gamma-\delta$ depends on the private model parameters $\gamma$ and $\delta$. If such a bound is available, the parties can fix $R=\lceil 2\ln n/\Delta_0\rceil$ from public information and the protocol terminates in logarithmically many rounds. If no public bound is known, the parties must use the worst-case value $R=n-k$ from Lemma~\ref{lem:parallel}; using a data-dependent stopping time instead would reveal the length of the parallel-peeling process.
\end{remark}

\subsection{Secure primitives and Protocol~2}

We use an arithmetic black box over $\mathbb{Z}_q$ with $q>(n-1)w_{\max}$ (so degrees do not wrap around) that supports: input sharing, addition, multiplication, comparison $[x<d]$ of a shared value with a public constant giving a \emph{shared bit}, and opening. Its communication and round costs are $C_{\mathrm{in}},C_{\mathrm{mul}},C_{\mathrm{cmp}}$ and $R_{\mathrm{in}},R_{\mathrm{mul}},R_{\mathrm{cmp}}$ respectively. We assume integer weights in $\{0,\ldots,w_{\max}\}$.

\medskip
\noindent\textbf{Protocol 2: Oblivious threshold peeling.} \emph{Public inputs:} $d=k-1$ and the number of rounds $R$. In the planted model, use $R=\min\{n-k,\lceil 2\ln n/\Delta_0\rceil\}$ if a public lower bound $\Delta_0\in(0,\Delta]$ is available, and $R=n-k$ otherwise; for a general graph, use $R=n$.
\begin{enumerate}[leftmargin=*]
  \item For each pair $u<v$, the party that owns the smaller vertex identifier secret-shares the weight $w(u,v)$ (which is $0$ for a non-edge). The owner of a pair is public, so no other party contributes. Set $[w(v,u)]=[w(u,v)]$, $[w(u,u)]=0$, and $[a_v]=1$ for all $v$ (the active indicator).
  \item For $s=0,\ldots,R-1$:
  \begin{enumerate}[label=(\alph*),leftmargin=*]
    \item Compute $[\deg(u)]=\sum_{v}[w(u,v)]\cdot[a_v]$ for all $u$ (at most $n^2$ multiplications).
    \item Compute $[b_u]=[\deg(u)\geq d]$ for all $u$ ($n$ comparisons).
    \item Update $[a_u]\leftarrow[a_u]\cdot[b_u]$ for all $u$ ($n$ multiplications).
  \end{enumerate}
  \item Open $a_u$ for all $u\in V$ and output $T=\{u: a_u=1\}$.
\end{enumerate}

\medskip
By construction $[a_u]$ is the indicator of $u\in A_s$ at round $s$ (a vertex that has once left stays out since $a_u$ is multiplied by $b_u$), and $[\deg(u)]$ is $\deg_{A_s}(u)$ for $u\in A_s$. Hence $T=A_R$. By Lemma~\ref{lem:parallel} or Lemma~\ref{lem:shrink}, the choices of $R$ above give $T=\core_d(G)$ (in the second case, on the event of Corollary~\ref{cor:cross}). The number of rounds is fixed and public, regardless of the actual input, so the length of the parallel-peeling process is not revealed.

\begin{theorem}[Security of Protocol~2]\label{thm:core-security}
In the hybrid model for the arithmetic black box, Protocol~2 securely realizes, against semi-honest adversaries and in the sense of Definition~\ref{def:sec}, the functionality that returns $A_R$. Consequently, on inputs with $A_R=\core_d(G)$ it realizes $\F_{\mathrm{Core}}$. This holds for every input if $R\geq n-|\core_d(G)|$, and in the planted model with probability at least $1-n^{-c}$ if $R\geq\lceil 2\ln n/\Delta_0\rceil$ and the assumptions of Theorem~\ref{thm:recovery} hold.
\end{theorem}

\begin{proof}
Correctness follows from the facts above and the absence of wraparound when $q>(n-1)w_{\max}$; the conditions under which $A_R=\core_d(G)$ are given by Lemmas~\ref{lem:parallel} and~\ref{lem:shrink}. For security, the only value the black box opens is the final vector $(a_u)_{u\in V}$, which is the characteristic vector of $T=A_R$. The simulator, given $x_C$ and $T$, runs the black-box simulator with the corrupted parties' inputs and output $T$. The sequence of gates (and hence the control flow) depends only on the public parameters $n,d,R,q$, so it is identical for all inputs. By the security of the arithmetic black box and composition, the real and simulated views are indistinguishable.
\end{proof}

On the event of Corollary~\ref{cor:cross}, $T$ equals the recovered clique, so Protocol~2 hides the peeling order and reveals nothing beyond the output. The remaining costs are secret-sharing the adjacency matrix and $O(n^2)$ multiplications per round.

\section{Complexity Analysis}

Let $r\leq n$ be the number of iterations in Protocol~1. Let $C_{\mathrm{agg}}(m,n)$ and $R_{\mathrm{agg}}(m,n)$ denote the communication and round complexity of one secure degree-aggregation invocation, as would be used if the degrees were re-aggregated at every iteration. Similarly, let $C_{\min}(m,n)$ and $R_{\min}(m,n)$ denote the corresponding costs of one secure minimum selection.

\paragraph{Protocol 1.} A protocol that re-aggregates in every iteration has total communication $O(r(C_{\mathrm{agg}}+C_{\min}))$ and round complexity $O(r(R_{\mathrm{agg}}+R_{\min}))$. Protocol~1 as given above has no aggregation step, so these become $O(rC_{\min})$ and $O(rR_{\min})$, saving a factor that depends on the aggregation cost.

\paragraph{Instantiating $\F_{\min}$.} A secure minimum over $N$ active vertices can be computed by a tournament tree with $N-1$ secure comparisons, each followed by an oblivious selection of the smaller value and its index, in $\lceil\log_2N\rceil$ sequential comparison levels. Over all iterations, the total number of comparisons is $\sum_{N=n-r+1}^{n}(N-1)\leq n^2/2$. If the arithmetic black box is used, the local shares of the $N$ active degrees must first be input into it, at an additional cost of $O(mNC_{\mathrm{in}})$ per iteration, or $O(mn^2C_{\mathrm{in}})$ in total. Apart from this input cost, Protocol~1 has communication $O(n^2(C_{\mathrm{cmp}}+C_{\mathrm{mul}}))$ and $O(n\log n\,(R_{\mathrm{cmp}}+R_{\mathrm{mul}}))$ rounds.

\paragraph{Protocol 2.} Each round has $O(n^2)$ multiplications and $n$ comparisons. Operations of the same kind can be run in parallel, so the round has depth $R_{\mathrm{cmp}}+O(R_{\mathrm{mul}})$. Input sharing costs $O(n^2C_{\mathrm{in}})$. In the planted model with a public lower bound $\Delta_0\le\Delta$ and $R=O(\Delta_0^{-1}\log n)$, the total is $O(\Delta_0^{-1}n^2\log n)$ multiplications and $O(\Delta_0^{-1}n\log n)$ comparisons; with the worst-case choice $R=n-k$, the per-round counts are multiplied by $R$.

\begin{table}[h]
\centering\small
\resizebox{\textwidth}{!}{%
\begin{tabular}{@{}llll@{}}
\toprule
Protocol & Reveals & Communication & Rounds\\
\midrule
Re-aggregating variant & $\pi,T$ & $O(r(C_{\mathrm{agg}}+C_{\min}))$ & $O(r(R_{\mathrm{agg}}+R_{\min}))$\\
Protocol 1 & $\pi,T$ & $O(rC_{\min})$ & $O(rR_{\min})$\\
Protocol 1, tournament min & $\pi,T$ & $O(n^2(C_{\mathrm{cmp}}+C_{\mathrm{mul}}))$ & $O(n\log n\,(R_{\mathrm{cmp}}+R_{\mathrm{mul}}))$\\
Protocol 2, $R$ rounds & $T$ & $O(n^2C_{\mathrm{in}}+R(n^2C_{\mathrm{mul}}+nC_{\mathrm{cmp}}))$ & $O(R_{\mathrm{in}}+R(R_{\mathrm{cmp}}+R_{\mathrm{mul}}))$\\
\bottomrule
\end{tabular}}
\caption{Cost summary. In the planted model, $R=O(\Delta_0^{-1}\log n)$ when a public lower bound $\Delta_0\le\Delta$ is available, and $R=n-k$ otherwise. The tournament row excludes the cost of inputting local shares. Costs are in terms of an arithmetic black box over $\mathbb{Z}_q$ and depend on the chosen backend and corruption threshold.}
\end{table}

Compared with the tournament instantiation of Protocol~1, Protocol~2 with a public $\Delta_0\le\Delta$ and $R=O(\Delta_0^{-1}\log n)$ uses only $O(\Delta_0^{-1}\log n\,(R_{\mathrm{cmp}}+R_{\mathrm{mul}}))$ rounds and fewer comparisons, at the price of a factor $O(\Delta_0^{-1}\log n)$ more multiplications (and input sharing of the adjacency matrix). It can therefore have lower communication when comparisons are much more expensive than multiplications. If no public lower bound on $\Delta$ is available and $R=n-k$ must be used, Protocol~2 is more expensive than Protocol~1 (cubic versus quadratic in $n$ in the worst case), which reflects the cost of hiding $\pi$; this regime should be used only when the privacy of the peeling order is essential. The number of rounds must be fixed from public information, since a data-dependent stopping time would reveal the length of the process.

\section{Concluding Remarks}

Under a hereditary density condition on the background graph and a suitable bound on the cross-edge probability, minimum-degree peeling preserves every vertex of a planted clique with high probability, returns exactly the planted clique when run down to $k$ vertices, and the $(k-1)$-core is exactly the planted clique. The proof rests on a uniform cross-degree bound and applies after arbitrary monotone deletion of cross edges and background edges; the model is restricted to backgrounds whose maximum density is below $\gamma(k-1)$, and we do not claim a comparison with the stronger adversaries of \cite{10.1006/jcss.2001.1773,khanna_et_al:LIPIcs.FSTTCS.2020.27}.

In the vertex-partitioned MPC model, Protocol~1 hides the degree values but reveals the peeling order and uses one secure minimum selection per iteration; Protocol~2 reveals only the final set, needing $O(\Delta_0^{-1}\log n)$ rounds when a public lower bound $\Delta_0\le\Delta$ is available and $R=n-k$ rounds otherwise. The costs of both are summarized in Table~1.

\bibliographystyle{alpha}
\bibliography{mybibliography}

\end{document}